# Analytical Modeling of Effective Aperture in Implanted Antennas for Wireless Powering Assessment

Mingxiang Gao, Zvonimir Šipuš, Cindy Karina, Jiajun Li, Myles Capstick, Niels Kuster, Anja K. Skrivervik

***Abstract*—This paper presents an analytical model for the effective aperture of implanted antennas and an efficient assessment method for RF wireless powering. By accounting for implantation depth and antenna excitation modes, the obtained analytical approximation accurately captures the effective aperture degradation caused by reactive near-field coupling with surrounding biological tissues. On this basis, the assessment method enables fast and accurate estimation of the implant’s received power directly from the incident power density in a Tx-only setup. The proposed approximation and the assessment method are validated across three practical implantable wireless power transfer systems, where the estimated results show close agreement with rigorous Tx–Rx baselines in numerical simulations and measurements.**

## I. Introduction

Wireless power transfer (WPT) technologies are crucial for next-generation implantable wireless bioelectronics and biosensors, offering an alternative to transcutaneous leads and bulky batteries while reducing infection risks and facilitating long-term operation and device miniaturization [1]–[4]. Depending on the transmission mechanisms and distance between the external transmitter (Tx) and the implanted receiver (Rx), WPT technologies can be broadly classified into near-field inductive or capacitive coupling and far-field radio frequency (RF) radiation approaches [5], [6]. While near-field WPT achieves high transfer efficiency over short distances, RF WPT offers greater powering range and spatial flexibility. As illustrated in Fig. 1, these advantages are beneficial for neuroscience studies involving freely moving animals and wireless powering of clinical implants, despite substantial losses in biological tissues.

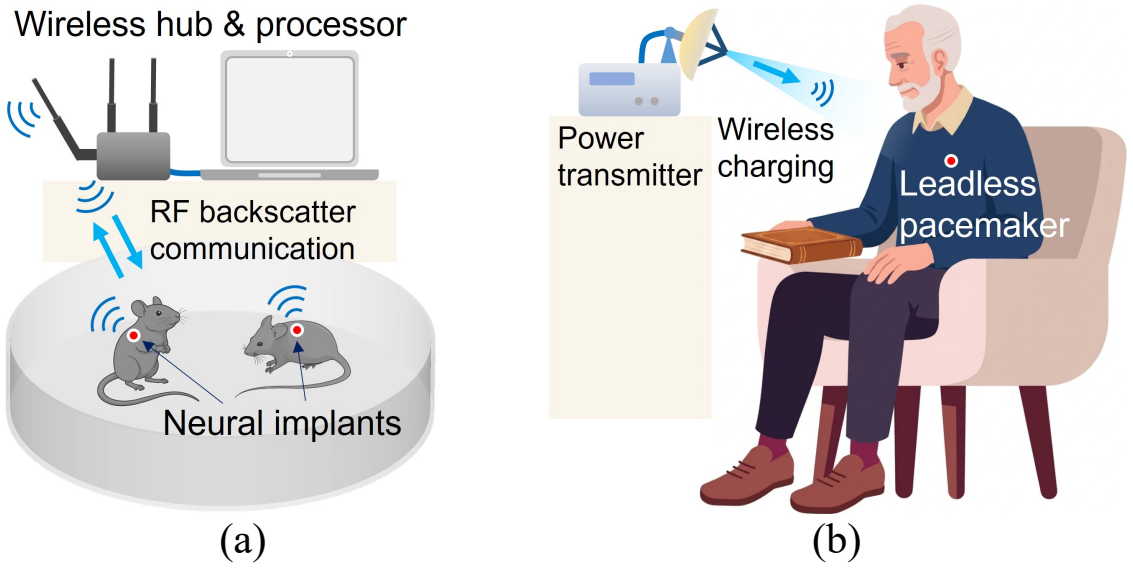

Fig. 1. Implantable RF wireless technology for (a) neuroscience research and (b) clinical practice (e.g., wireless charging of leadless pacemakers [7]).

In RF WPT systems, the effective aperture of the implanted receiving antenna is a key determinant of the power received by the implant [8]. Accurately characterizing this parameter is therefore essential for efficient link budget assessment and implant design under exposure safety constraints. However, prior study on antenna effective aperture in lossy media have been limited to unbounded lossy environments and Hertzian dipoles exciting $TM_{01}$ mode, without accounting for the air–body interface or other excitation modes relevant to implantable wireless devices [9]. To characterize the key properties of receiving antennas used in biomedical implants, more comprehensive analytical modeling is required. Analytical modeling based on simplified body geometries provides physical insight into the fundamental bounds of implantable wireless systems and guides implant design without costly numerical simulations [10]. Previous analytical studies have established models for assessing losses and radiation efficiency [11]–[16], thereby identifying optimal frequencies [17]–[21] and theoretical efficiency limits [22], [23]. Building upon these studies, this work derives closed-form approximations for the effective aperture of implanted antennas, accounting for implantation depth, encapsulation dimensions, tissue dielectric properties, and excitation modes. Furthermore, an efficient received-power assessment method is established, enabling the received power to be estimated from the incident power density at the implant location obtained through a Tx-only scenario, without explicitly modeling the implant as an Rx.

This paper is organized as follows. Section II presents the analytical modeling of implanted antennas and derives analytical expressions of the effective aperture. Section III validates the proposed model and demonstrates its application to assess received power in three implantable RF WPT systems through simulations and measurements. Finally, Section IV concludes the paper.

M. Gao was with the Department of Information Technology and Electrical Engineering, ETH Zurich, and also with the IT’IS Foundation, Zurich, Switzerland. (*Corresponding author: Mingxiang Gao.*)

Z. Sipus is with the Faculty of Electrical Engineering and Computing, University of Zagreb, Zagreb, Croatia.

C. Karina and N. Kuster are with the Department of Information Technology and Electrical Engineering, ETH Zurich, and also with the IT’IS Foundation, Zurich, Switzerland.

J. Li, and A. K. Skrivervik are with the Microwaves and Antennas Group, EPFL, Lausanne, Switzerland.

M. Capstick is with the IT’IS Foundation, Zurich, Switzerland.

## II. Modeling and Derivation

### *A. Modeling of Implanted Antennas for Wireless Power Transfer*

To investigate the performance of an implanted antenna acting as a Rx in a RF WPT system, a canonical model consisting of an elementary dipole source embedded in a planar body phantom is considered, as shown in Fig. 2. To maximize the received power from electromagnetic waves incident perpendicular to the air–body interface, the orientation of the dipole source is set parallel to the interface, i.e., a $z$-oriented dipole source in Fig. 2. Since this dipole source is embedded within a lossy medium, it needs to be enclosed by a small lossless sphere with the radius $r_{\text{impl}}$, representing the implant encapsulation. Here this dipole source can be an electric dipole source or magnetic dipole source to model different electrically small antenna within the implant.

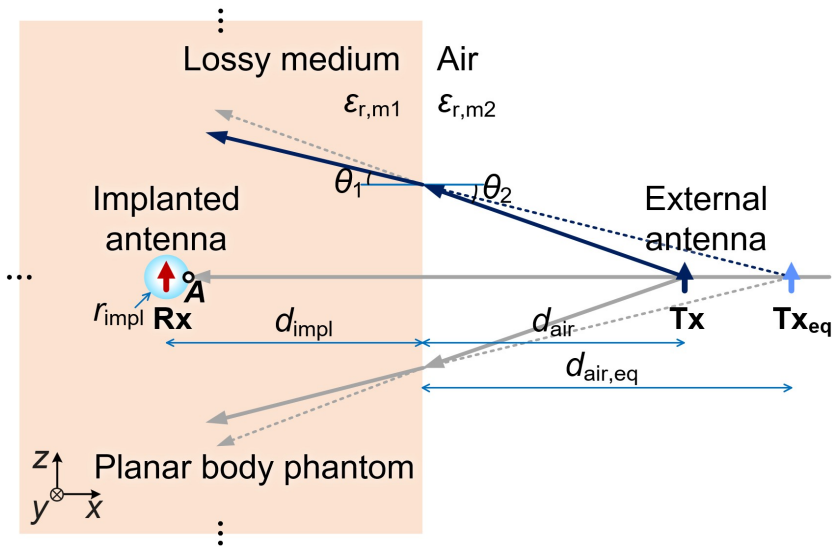

Fig. 2. Schematic illustration of the wireless power transfer process to an implanted antenna (Rx) embeeded in a planar body phantom.

In this model, the host body is represented by a planar body phantom occupying the left half-space, thereby facilitating the analytical assessment of wave propagation from air into body phantom. The phantom is assigned a complex relative permittivity $\varepsilon_{\mathrm{r,m1}}$ derived from the four-region Cole–Cole model [24] to account for lossy biological tissue. The implanted antenna, serving as the Rx, is embedded in the phantom at a depth $d_{\mathrm{impl}}$ below the air–body interface. The right half-space represents air (free space) with $\varepsilon_{\mathrm{r,m2}} = 1$. For the external Tx, a representative configuration is considered for analytical convenience. The external antenna, serving as the Tx, is positioned at a distance $d_{\mathrm{air}}$ from the air–body interface and aligned with the implant along the direction perpendicular to the interface. It is modeled as an elementary source with a gain $G_{\mathrm{ext}}$ directed toward the implant. The distance $d_{\mathrm{air}}$ is assumed to be sufficiently larger than the wavelength in air $\lambda_{\mathrm{m2}}$ to ensure that the Rx is in the far-field region, such that power transfer is dominated by propagating waves rather than near-field coupling.

To assess the power transmission characteristics of the implantable RF WPT system, the Friis transmission equation cannot be applied directly due to the presence of the body phantom. The effects of wave scattering, including electromagnetic wave reflection and refraction at the air–body interface, as well as propagation losses within the lossy medium, must therefore be considered.

The refraction of spherical waves radiated by the external Tx is illustrated in Fig. 1. Specifically, an incident wave approaching the interface with the incident angle $\theta_2$ is refracted by the phantom with an angle of refraction $\theta_1$. According to the Snell’s Law for lossy media [25], for $\theta$ angles close to normal, $\theta_2$ and $\theta_1$ are related by

$$\frac{\sin\theta_2}{\sin\theta_1} \approx \frac{\beta_{\mathrm{m1}}}{\beta_{\mathrm{m2}}} = \frac{k'_{\mathrm{m1}}}{k'_{\mathrm{m2}}}, \tag{1}$$

where $\beta$ represents the intrinsic phase constant of the considered medium, and $k'$ is the real part of the complex wavenumber of the considered medium.

For the considered configuration, in which the external Tx and implanted Rx aligned normal to the air–body interface, it meets the condition of $\theta_2 \rightarrow 0$ and $\theta_1 \rightarrow 0$. Accordingly, their ratio is derived as

$$\frac{\sin\theta_2}{\sin\theta_1} \approx \frac{\tan\theta_2}{\tan\theta_1} \approx \frac{\theta_2}{\theta_1}. \tag{2}$$

An equivalent transmitter $\mathrm{Tx_{eq}}$ can then be obtained by backward extrapolation of the electromagnetic waves propagating within the body phantom. As illustrated in Fig. 2, the equivalent distance $d_{\mathrm{air,eq}}$ between the air–body interface and $\mathrm{Tx_{eq}}$ can be determined from the geometric relationship as

$$d_{\mathrm{air}} \tan\theta_2 = d_{\mathrm{air,eq}} \tan\theta_1, \tag{3}$$

$$d_{\mathrm{air,eq}} = \frac{\tan\theta_2}{\tan\theta_1} d_{\mathrm{air}} \approx \frac{\sin\theta_2}{\sin\theta_1} d \approx \frac{k'_{\mathrm{m1}}}{k'_{\mathrm{m2}}} d_{\mathrm{air}}. \tag{4}$$

On this basis, the spherical wave spreading (i.e., the radiated power density attenuates by the square of the propagation distance) needs to be corrected to incorporate the effects due to wave refraction at the air–body interface. By shifting the original source Tx to the equivalent source $\mathrm{Tx_{eq}}$ and thus transforming the spreading distance, the power density changes due to refraction at the air–body interface can be quantified by the corresponding efficiency term $\eta_{\mathrm{refraction}}^{\mathrm{air–body}}$ as

$$\eta_{\mathrm{refraction}}^{\mathrm{air–body}} = \frac{\left(d_{\mathrm{air}} + d_{\mathrm{impl}}\right)^2 d_{\mathrm{air,eff}}^2}{d_{\mathrm{air}}^2 \left(d_{\mathrm{air,eff}} + d_{\mathrm{impl}}\right)^2}. \tag{5}$$

For the reflection at the air–body interface, the corresponding losses can be approximately calculated from the intrinsic impedances $Z$ of the two media

$$\eta_{\mathrm{reflection}}^{\mathrm{air–body}} \approx \frac{\mathrm{Re}\left[\left|T_{\mathrm{air–body}}\right|^2 / Z_{\mathrm{m1}}\right]}{\mathrm{Re}\left(1/Z_{\mathrm{m2}}\right)}, \; T_{\mathrm{air–body}} = \frac{2Z_{\mathrm{m1}}}{Z_{\mathrm{m1}} + Z_{\mathrm{m2}}}. \tag{6}$$

The losses due to propagating wave absorption in the lossy medium, from the incident air–body interface to the closest boundary of the implant encapsulation (i.e., point $A$ in Fig. 2), can be expressed as

$$\eta_{\mathrm{propagation}} = e^{-2k''_{\mathrm{m1}}\left(d_{\mathrm{impl}} - r_{\mathrm{impl}}\right)} \tag{7}$$

Therefore, the power transmission coefficient $|S_{12}|^2$ between the external Tx (Port 2, transmitted power denoted as $P_{\mathrm{ext,Tx}}$) and the implanted Rx (Port 1, received power denoted as $P_{\mathrm{impl,Rx}}$) can be approximated by the product of the power density reaching the implant encapsulation (point $A$) and the effective aperture $A_{\mathrm{e,impl}}$ of the implanted antenna, normalized to the transmitted power, i.e.,

$$\begin{aligned}
&\left|S_{12}\right|^2 = \frac{P_{\mathrm{impl,Rx}}}{P_{\mathrm{ext,Tx}}} \\
&= \frac{1}{P_{\mathrm{ext,Tx}}} \frac{P_{\mathrm{ext,Tx}} G_{\mathrm{ext}}}{4\pi\left(d_{\mathrm{air}} + d_{\mathrm{impl}}\right)^2} \cdot \eta_{\mathrm{refraction}}^{\mathrm{air–body}} \cdot \eta_{\mathrm{reflection}}^{\mathrm{air–body}} \cdot \eta_{\mathrm{propagation}} \cdot A_{\mathrm{e,impl}} \\
&= \frac{G_{\mathrm{ext}}}{4\pi} \frac{d_{\mathrm{air,eq}}^2}{d_{\mathrm{air}}^2 \left(d_{\mathrm{air,eq}} + d_{\mathrm{impl}}\right)^2} \cdot \eta_{\mathrm{reflection}}^{\mathrm{air–body}} \cdot \eta_{\mathrm{propagation}} \cdot A_{\mathrm{e,impl}}.
\end{aligned} \tag{8}$$

As indicated by the above equation, the effective aperture of the implanted antenna is a key parameter in determining the transmission characteristics of the implantable RF WPT system.

### *B. Analytical Expression for the Effective Aperture of Implanted Antennas*

To characterize the effective aperture of an implanted antenna, one approach is to apply the reciprocity theorem of microwave networks to reformulate the power transmission coefficient of the RF WPT system, allowing the effective aperture to be analytically expressed.

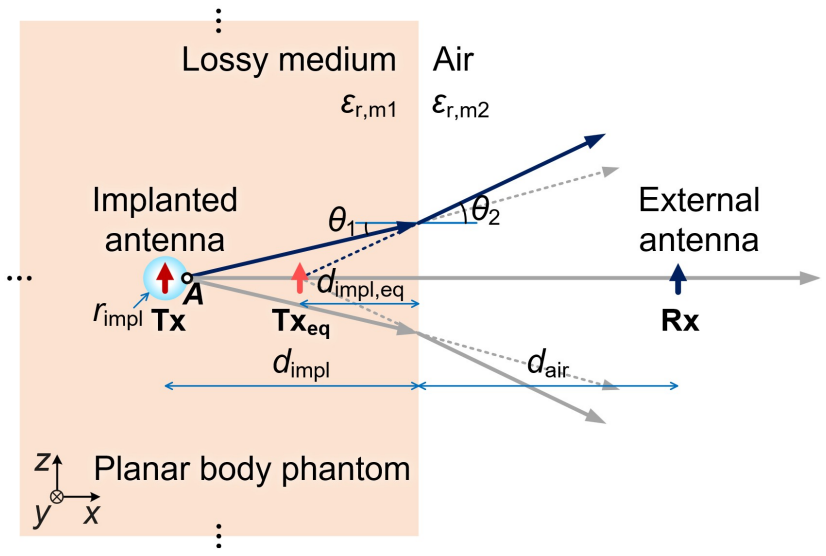

Fig. 3. Schematic illustration of the wireless telemetry process from an implanted antenna (Tx) embeeded in a planar body phantom.

Following the same model as that described above, the roles of the two antennas are reversed, i.e., the implanted antenna acts as the Tx, while the external antenna serves as the Rx, as shwon in Fig. 3. According to the derivations presented in [14]–[16], the power transmission coefficient $|S_{21}|^2$ between the implanted Tx (Port 1, transmitted power denoted as $P_{\mathrm{impl,Tx}}$) and the external Rx (Port 2, received power denoted as $P_{\mathrm{ext,Rx}}$) can be expressed as

$$\begin{aligned}
&\left|S_{21}\right|^2 = \frac{P_{\mathrm{ext,Rx}}}{P_{\mathrm{impl,Tx}}} \\
&= \frac{1}{P_{\mathrm{impl,Tx}}} \frac{P_{\mathrm{impl,Tx}} D_{\mathrm{impl}}}{4\pi\left(d_{\mathrm{impl}} + d_{\mathrm{air}}\right)^2} \eta_{\mathrm{near\ field}} \cdot \eta_{\mathrm{propagation}} \cdot \eta_{\mathrm{reflection}}^{\mathrm{body–air}} \cdot \eta_{\mathrm{refraction}}^{\mathrm{body–air}} \cdot \frac{\lambda_{\mathrm{m2}}^2 G_{\mathrm{ext}}}{4\pi} \\
&= \frac{D_{\mathrm{impl}} G_{\mathrm{ext}} \lambda_{\mathrm{m2}}^2}{\left(4\pi\right)^2} \frac{d_{\mathrm{impl,eq}}^2}{d_{\mathrm{impl}}^2 \left(d_{\mathrm{impl,eq}} + d_{\mathrm{air}}\right)^2} \eta_{\mathrm{near\ field}} \cdot \eta_{\mathrm{propagation}} \cdot \eta_{\mathrm{reflection}}^{\mathrm{body\text{-}air}}.
\end{aligned} \tag{9}$$

where $D_{\mathrm{impl}}$ is the directivity of an elementary dipole (e.g., for the fundamental mode, $D_{\mathrm{impl}} = 1.76$ dBi in the direction towards the Tx), $\eta_{\mathrm{near\ field}}$ quantifies the losses due to the implant’s reactive near field coupling with the surrounding body phantom, $\eta_{\text{reflection}}^{\text{body–air}}$ and $\eta_{\text{refraction}}^{\text{body–air}}$ represent the reflection and refraction losses at the body–air interface, respectively, and $d_{\text{impl,eq}}$ denotes the implantation depth of the equivalent transmitter $\text{Tx}_{\text{eq}}$ within the body phantom. Similar to the previous analysis, it can be deduced that

$$d_{\text{impl,eq}} \approx \frac{\tan\theta_1}{\tan\theta_2} d_{\text{impl}} \approx \frac{\sin\theta_1}{\sin\theta_2} d_{\text{impl}} = \frac{k'_{\text{m2}}}{k'_{\text{m1}}} d_{\text{impl}}. \tag{10}$$

$$\eta_{\text{reflection}}^{\text{body–air}} \approx \frac{\text{Re}\left[\left|T_{\text{body–air}}\right|^2 / Z_{\text{m2}}\right]}{\text{Re}\left(1/Z_{\text{m1}}\right)}, \; T_{\text{body–air}} = \frac{2Z_{\text{m2}}}{Z_{\text{m1}} + Z_{\text{m2}}}. \tag{11}$$

By the reciprocity theorem, $|S_{12}|^2=|S_{21}|^2$, thus we can deduce

$$\begin{aligned} &\frac{d_{\text{air,eq}}^2}{d_{\text{air}}^2\left(d_{\text{air,eq}} + d_{\text{impl}}\right)^2} \eta_{\text{reflection}}^{\text{air–body}} \cdot A_{\text{e,impl}} \\ &= \frac{D_{\text{impl}}\lambda_{\text{m2}}^2}{4\pi} \frac{d_{\text{impl,eq}}^2}{d_{\text{impl}}^2\left(d_{\text{impl,eq}} + d_{\text{air}}\right)^2} \eta_{\text{near field}} \cdot \eta_{\text{reflection}}^{\text{body-air}}. \end{aligned} \tag{12}$$

Since the reflection losses of two opposite incident directions satisfy

$$\eta_{\text{reflection}}^{\text{air–body}} \approx \left[\text{Re}\left(1/Z_{\text{body}}\right)\left|Z_{\text{body}}\right|\right]^2 \eta_{\text{reflection}}^{\text{body-air}} \approx \eta_{\text{reflection}}^{\text{body-air}}, \tag{13}$$

and by using (3) and (10), the effective aperture $A_{\text{e,impl}}$ can therefore be determined as

$$\begin{aligned} A_{\text{e,impl}} &= \frac{D_{\text{impl}}\lambda_{\text{m2}}^2}{4\pi} \eta_{\text{near field}} \frac{d_{\text{impl,eq}}^2}{d_{\text{impl}}^2\left(d_{\text{impl,eq}} + d_{\text{air}}\right)^2} \frac{d_{\text{air}}^2\left(d_{\text{air,eq}} + d_{\text{impl}}\right)^2}{d_{\text{air,eq}}^2} \\ &= \frac{D_{\text{impl}}\lambda_{\text{m2}}^2}{4\pi} \eta_{\text{near field}} \frac{\left(\dfrac{k'_{\text{m1}}}{k'_{\text{m2}}} d_{\text{air}} + d_{\text{impl}}\right)^2}{\left(\dfrac{k'_{\text{m1}}}{k'_{\text{m2}}}\right)^4 \left(d_{\text{air}} + \dfrac{k'_{\text{m2}}}{k'_{\text{m1}}} d_{\text{impl}}\right)^2} \approx \frac{D_{\text{impl}}\lambda_{\text{m1}}^2}{4\pi} \eta_{\text{near field}}. \end{aligned} \tag{14}$$

Specifically, based on the analytical approximation of the reactive near-field losses of implanted antennas [15], the effective aperture of an electric-type implanted antenna can be written as

$$A_{\text{e,impl}} \approx \frac{D_{\text{impl}}\lambda_{\text{m1}}^2}{4\pi} \frac{e^{2k''_{\text{m1}}(d_{\text{impl}} - r_{\text{impl}})} \text{Re}\left[jZ_{\text{m1}} \hat{H}_n'^{(2)}(k_{\text{m1}}d_{\text{impl}}) \cdot \hat{H}_n^{(2)*}(k_{\text{m1}}d_{\text{impl}})\right]}{\text{Re}\left[jZ_{\text{m1}} \hat{H}_n'^{(2)}(k_{\text{m1}}r_{\text{impl}}) \cdot \hat{H}_n^{(2)*}(k_{\text{m1}}r_{\text{impl}})\right]}. \tag{15}$$

where $\hat{H}_n$ denotes the Schelkunoff spherical Hankel functions with the excited spherical modes of index $n$ [26]. This established expression for near-field losses accounts for the losses from the implant encapsulation (point $A$) to the closest body–air interface. For the fundamental mode ($n = 1$, i.e., $\text{TM}_{01}$ mode), it can be simplified to

$$\begin{aligned} &A_{\text{e,impl}} \\ &\approx \frac{D_{\text{impl}}\lambda_{\text{m1}}^2}{4\pi} \frac{\text{Re}\left\{Z_{\text{m1}}\left[\left|k_{\text{m1}}\right|^2 + 2k''_{\text{m1}}d_{\text{impl}}^{-1} + \left(1 - k_{\text{m1}}^*/k_{\text{m1}}\right)d_{\text{impl}}^{-2} - jk_{\text{m1}}^{-1}d_{\text{impl}}^{-3}\right]\right\}}{\text{Re}\left\{Z_{\text{m1}}\left[\left|k_{\text{m1}}\right|^2 + 2k''_{\text{m1}}r_{\text{impl}}^{-1} + \left(1 - k_{\text{m1}}^*/k_{\text{m1}}\right)r_{\text{impl}}^{-2} - jk_{\text{m1}}^{-1}r_{\text{impl}}^{-3}\right]\right\}} \\ &\approx \frac{D_{\text{impl}}\lambda_{\text{m1}}^2}{4\pi} \frac{\text{Re}\left\{Z_{\text{m1}}\left[\left|k_{\text{m1}}\right|^2 - jk_{\text{m1}}^{-1}d_{\text{impl}}^{-3}\right]\right\}}{\text{Re}\left\{Z_{\text{m1}}\left[\left|k_{\text{m1}}\right|^2 - jk_{\text{m1}}^{-1}r_{\text{impl}}^{-3}\right]\right\}}. \end{aligned} \tag{16}$$

For a magnetic-type implanted antenna, the effective aperture is adjusted accordingly as

$$A_{\text{e,impl}} \approx \frac{D_{\text{impl}}\lambda_{\text{m1}}^2}{4\pi} \frac{e^{2k''_{\text{m1}}(d_{\text{impl}} - r_{\text{impl}})} \text{Re}\left[jZ_{\text{m1}}^{-1} \hat{H}_n'^{(2)}(k_{\text{m1}}d_{\text{impl}}) \cdot \hat{H}_n^{(2)*}(k_{\text{m1}}d_{\text{impl}})\right]}{\text{Re}\left[jZ_{\text{m1}}^{-1} \hat{H}_n'^{(2)}(k_{\text{m1}}r_{\text{impl}}) \cdot \hat{H}_n^{(2)*}(k_{\text{m1}}r_{\text{impl}})\right]}. \tag{17}$$

For the fundamental mode ($n = 1$, i.e., $\text{TE}_{01}$ mode), it is simplified as

$$A_{\text{e,impl}} \approx \frac{D_{\text{impl}}\lambda_{\text{m1}}^2}{4\pi} \frac{\left|k_{\text{m1}}\right|^2 + 2k''_{\text{m1}}d_{\text{impl}}^{-1}}{\left|k_{\text{m1}}\right|^2 + 2k''_{\text{m1}}r_{\text{impl}}^{-1}}. \tag{18}$$

The derived effective aperture characterizes the implanted antenna as a whole, including the dipole source and its encapsulation, rather than the source alone. Unlike prior study limited to an unbounded lossy medium and a point source exciting the $\text{TM}_{10}$ mode [9], the proposed model accounts for the air–body interface through reflection and refraction efficiencies and accommodates both electric- and magnetic-type sources with arbitrary spherical-mode excitations. As an ideal dipole source is considered, ohmic losses are neglected in the modeling. Furthermore, the antenna encapsulation is explicitly incorporated into the model, providing a realistic representation of biomedical implants.

Compared to an electrically small antenna operating in free space [27], analytical approximation reveals that the effective aperture of an implanted antenna is additionally degraded by reactive near-field losses arising from coupling with the surrounding biological tissue, which are primarily governed by the encapsulation size, implantation depth, antenna excitation modes, and tissue permittivity. For a given antenna type, fundamental mode excitation minimizes reactive near-field losses compared to higher-order mode excitations, thereby yielding the maximum achievable effective aperture. Notably, the encapsulation permittivity does not affect the derived effective aperture for an ideal dipole source, as it does not alter the reactive near-field losses within the surrounding lossy tissue. Nevertheless, in practical implementations, a higher encapsulation permittivity can increase the antenna's radiation resistance, thereby mitigating the impact of ohmic losses on the realized received power.

## III. Validation and Applications

This section validates the proposed analytical approximation of the effective aperture by examining several implantable RF WPT systems through full-wave simulations and experimental measurements. Furthermore, an assessment method for efficient estimating the power received by an implantable antenna is presented, and its applicability is verified through case studies.

### *A. Simulation of Brain Implants within a Human Head Model*

The proposed analytical approximation is first applied to assess RF wireless powered miniature brain implants. As shown in Fig. 4, two 1.4-GHz implanted antennas are considered separately: a meandered dipole (electric-type) and a loop antenna (magnetic-type), both made of a perfect electric conductor (PEC) and enclosed within a spherical lossless encapsulation ($r_{\text{impl}} = 2$ mm and $\varepsilon_{\text{r}} = 4$). Using the human anatomical model Duke [28] as the host, the implant (as the Rx) is positioned beneath the dura mater, surrounded by gray matter and cerebrospinal fluid, at a depth of around 2 cm from the implant center to the closest scalp surface. Each implanted antenna is oriented along the $y$-axis, parallel to an external dipole antenna (as the Tx) located 3.5 cm from the scalp.

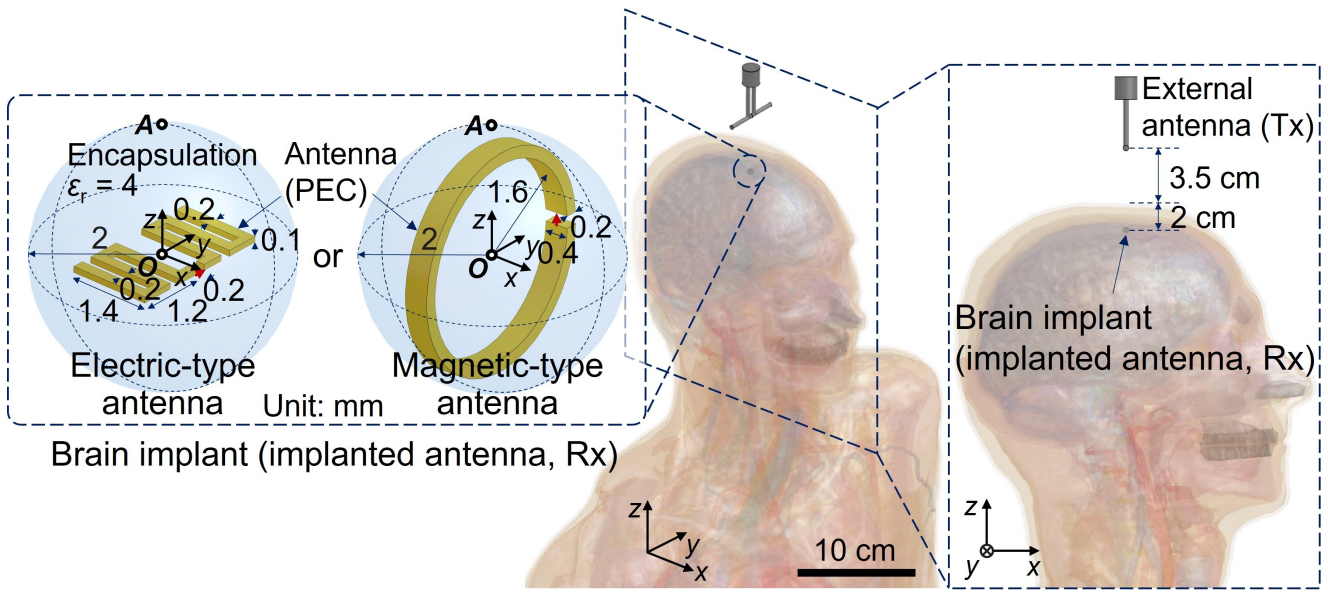

Fig. 4. Numerical model of a minature brain implant positioned beneth the dura mater in the head of an anatomical human model Duke.

A full-wave electromagnetic simulation of this RF WPT system is conducted using the finite-difference time-domain (FDTD) solver within the multiphysics platform Sim4Life V9.0, as illustrated in Fig. 5(a). With a refined mesh distribution around the implant, the power transmission coefficients between the external Tx and the implanted Rx (electric- and magnetic-type antennas) are separately determined to be −35.52 dB and −30.64 dB, respectively, excluding the reflection losses at all ports. Although simulations of Tx-Rx scenarios can rigorously characterize RF WPT links, performing repeated simulations for alternative implant configurations (e.g., different locations or orientations) is computationally prohibitive.

To overcome this limitation, an efficient method for wireless powering assessment is to estimate the received power using the implant's effective aperture. By constructing a simplified scenario containing exclusively the Tx and the host body, one can first determine the incident power density $\mathrm{Re}(S)$ reaching the target implant encapsulation boundary (point *A*). Therefore, the power received by the implant $P_{\mathrm{impl,Rx}}$ is estimated as

$$P_{\mathrm{impl,Rx}} = \mathrm{Re}(S) \cdot A_{\mathrm{e,impl}} \cdot \left| \hat{\rho}_{\mathrm{w}} \cdot \hat{\rho}_{\mathrm{r}} \right|^2, \tag{19}$$

where $\hat{\rho}_{\mathrm{w}}$ and $\hat{\rho}_{\mathrm{r}}$ represent the polarization unit vectors of the incident E-field and the implanted antenna, respectively, to account for the polarization loss factor.

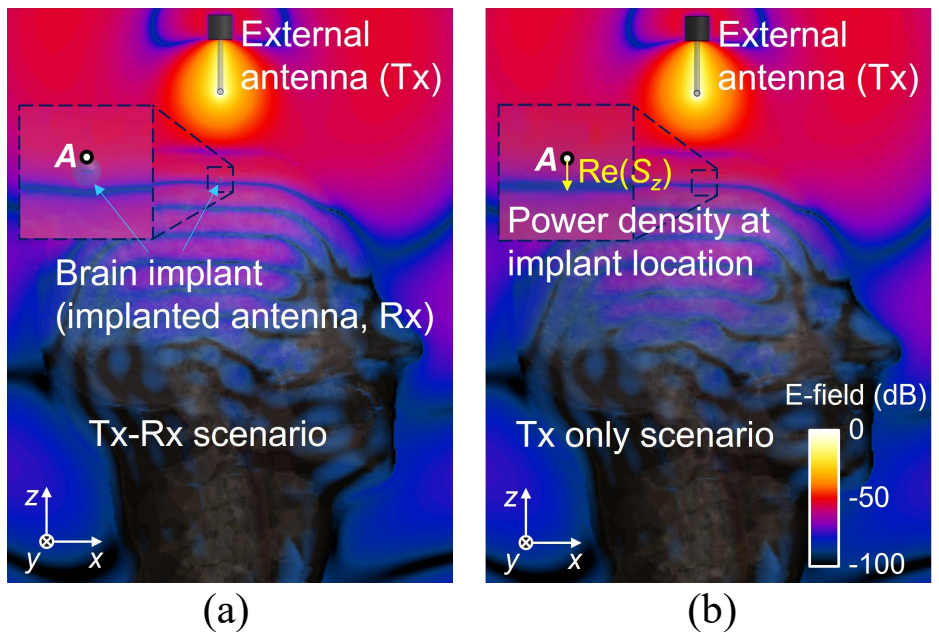

Fig. 5. Simulated instantaneous E-field distributions on the *x-z* plane cross section of the head at 1.4 GHz for the (a) Tx-Rx and (b) Tx only scenarios. The peak spatial specific absorption rate averaged over 10 g of tissue ($\mathrm{psSAR}_{10\mathrm{g}}$) is 0.17 W/kg in both scenarios, well below the 2 W/kg limit [29].

For this brain implant, given that the dominant medium surrounding the implant is brain gray matter ($\varepsilon_{\mathrm{r}} \approx 50.99 - j15.07$ at 1.4 GHz), the effective aperture $A_{\mathrm{e,impl}}$ of the implanted electric-type antenna (see details in Fig. 4) can be analytically approximated as $1.96 \times 10^{-5}\ \mathrm{m}^2$. As shown in Fig. 5(b), in a simplified scenario comprising only the external dipole antenna ($P_{\mathrm{Tx}} = 20$ dBm) and the anatomical head model, the incident power density reaching the implant encapsulation boundary (point *A*) along the *z*-direction (normal incidence to the implant aperture) is simulated as 1.34 $\mathrm{W/m}^2$. Accordingly, the received power of the brain implant is estimated to be −15.81 dBm, differing by only −0.29 dB from the baseline value of −15.52 dBm obtained from the rigorous Tx-Rx simulation. For the implanted magnetic-type antenna, the effective aperture $A_{\mathrm{e,impl}}$ is analytically approximated as $6.72 \times 10{-}5\ \mathrm{m}^2$, yielding an estimated received power of −10.46 dBm. This estimate differs by only 0.18 dB from the baseline value of −10.64 dBm from the rigorous Tx-Rx simulation.

The results demonstrate that the proposed effective-aperture-based method efficiently characterizes WPT links for implantable wireless systems. Furthermore, this assessment method significantly reduces the computational overhead of iterative simulations during the antenna design and placement planning phases of the implant. It also reduces numerical model complexity by eliminating the need for high-density mesh refinement in local areas of the implant.

### *B. Simulation of a Smart Capsule within the Stomach of a Human Model*

To verify the practicality of the proposed assessment method for implants with various geometries, an RF wireless powered smart capsule ingested into the digestive tract is further investigated. As shown in Fig. 6, the ingestible capsule antenna is modeled as a 2.45-GHz short dipole antenna (made of a perfect electric conductor) enclosed within a capsule-shape lossless encapsulation ($\varepsilon_{\mathrm{r}} = 4$). According to the analysis of capsule-shaped antenna in [20], the effective radius of this capsule antenna $r_{\mathrm{impl}}$ can be approximated as the circumradius of the antenna conductors within the encapsulation, i.e., $r_{\mathrm{impl}} \approx (3.5^2 + 4^2)^{0.5} \approx 5.32\ \mathrm{mm}$. The host body being studied is the human anatomical model Yoon-sun [30]. The capsule (as the Rx) is situated within the stomach, surrounded primarily by the stomach content and stomach wall, at a depth of around 5 cm from the capsule center to the closest anterior body surface. The capsule dipole antenna is oriented in the *y*-direction, parallel to an external dipole antenna (as the Tx) located 1 cm from the body surface.

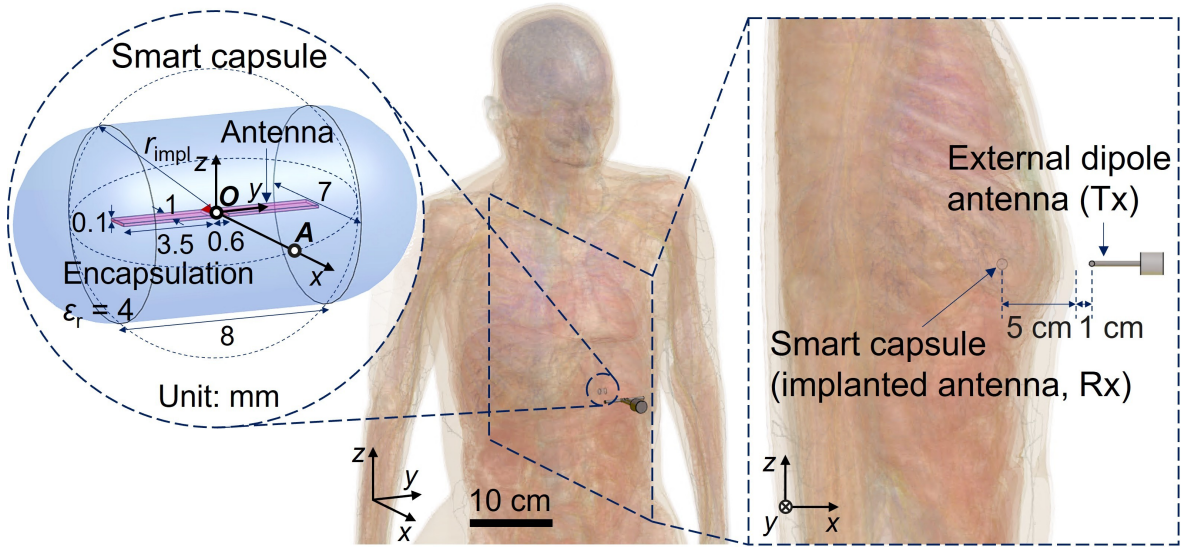

Fig. 6. Numerical model of a smart capsule positioned within the stomach of an anatomical human model Yoon-sun.

Similar to Section III A, a full-wave electromagnetic simulation of the RF WPT system is performed using Sim4Life V9.0, as illustrated in Fig. 7(a). For this Tx-Rx scenario, the power transmission coefficient between the external Tx and the implanted Rx is rigorously characterized as −33.40 dB, excluding the reflection losses of both ports.

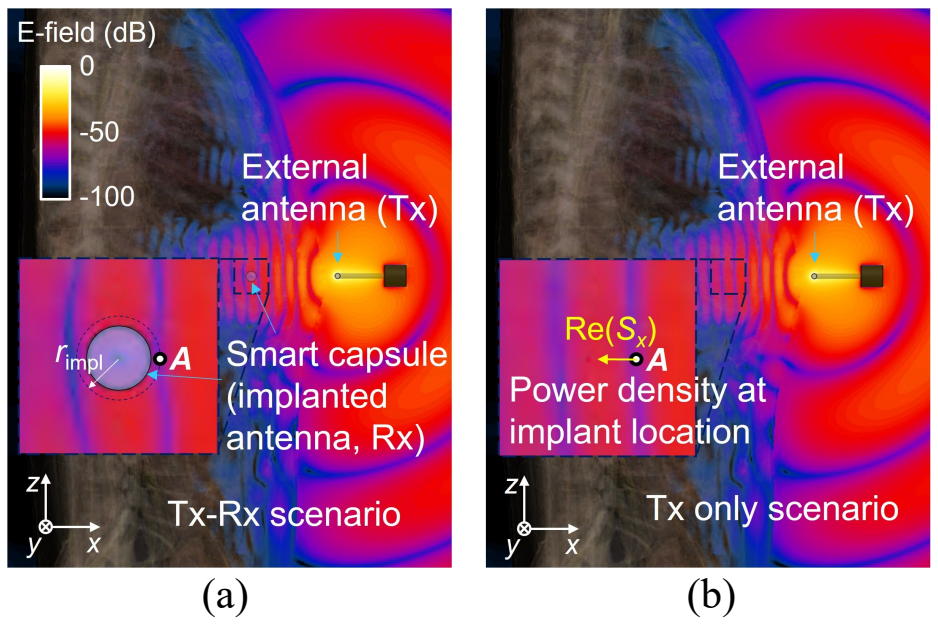

Fig. 7. Simulated instantaneous E-field distributions on the x-z plane cross section of the torso at 2.45 GHz for the (a) Tx-Rx and (b) Tx only scenarios. The $\mathrm{psSAR}_{10\mathrm{g}}$ is 0.51 W/kg in both scenarios, below the 2 W/kg limit [29].

To validate the proposed method for efficient assessment of received power, a simplified scenario featuring only the Tx and the host body is constructed, as shown in Fig. 7(b). Since the dominant medium surrounding the capsule is stomach content ($\varepsilon_{\mathrm{r}} \approx 52.73 - j12.76$ at 2.45 GHz), the effective aperture $A_{\mathrm{e,impl}}$ of the capsule (see details in Fig. 6) can be analytically approximated as $2.92 \times 10^{-5}\ \mathrm{m}^2$. For an external dipole antenna with a transmit power of $P_{\mathrm{Tx}} = 14$ dBm, the simulated incident power density at the implant encapsulation boundary (point *A*) is 0.31 $\mathrm{W/m}^2$ along the *x*-direction (normal incident to the capsule aperture). This results an estimated received power of −20.44 dBm, exhibiting a deviation of −1.04 dB compared to the baseline of −19.40 dBm from the rigorous Tx-Rx scenario. The deviation is mainly attributed to variations in near-field losses due to the heterogeneous tissues surrounding the capsule, as well as the geometric approximation of the capsule's effective radius, which neglects the hemispherical ends.

## C. *Measurement of a Ceramic-Encapsulated Antenna Implanted in a Cylindrical Liquid Body Phantom*

The proposed model and assessment method are further validated through measurements of an implantable RF WPT system.

As shown in Fig. 8(a), the 2.45-GHz implanted antenna comprises a circular substrate enclosed by two low-loss $Al_2O_3$ ceramic hemispheres (alumina 99%, $\varepsilon_r = 9.8 - j0.001$). A meander dipole antenna is fabricated on a 0.1-mm-thick polyimide substrate ($\varepsilon_r = 3.5 - j0.0025$) with 18-µm thick copper traces. To transition from the unbalanced semi-rigid cable (EZ-34, EZ Form Cable) to the balanced feeding stripline of the dipole, a chip balun (2450BL15B050, Johanson Technology) is used. To mimic the lossy host body, a cylindrical acrylic container filled with Head Tissue Simulating Liquid (HBBL600-10000, SPEAG) with a complex permittivity of $\varepsilon_r = 40.97 - j13.21$ at 2.45 GHz (measured by a dielectric probe DAK 3.5, SPEAG) is used as the liquid phantom. The implanted antenna (Rx), oriented in the *y*-direction, is centered within the phantom. A *y*-oriented external dipole antenna (D2450V2, SPEAG), acting as the Tx, is placed 0.5 cm away from the container with a port transmit power $P_{Tx} = 23.16$ dBm. After excluding coaxial cable and balun losses, the received power at the implanted antenna port is measured as $P_{Rx} = -13.74$ dBm using a power sensor (NRP33T, Rohde & Schwarz). For numerical verification, full-wave simulations of the Tx-Rx setup in Sim4Life V9.0 yield a transmission coefficient $|S_{12}| = -36.35$ dB at 2.45 GHz, as shown in Fig. 8(b) and (c), corresponding to a simulated $P_{Rx} = -13.19$ dBm under the same $P_{Tx}$.

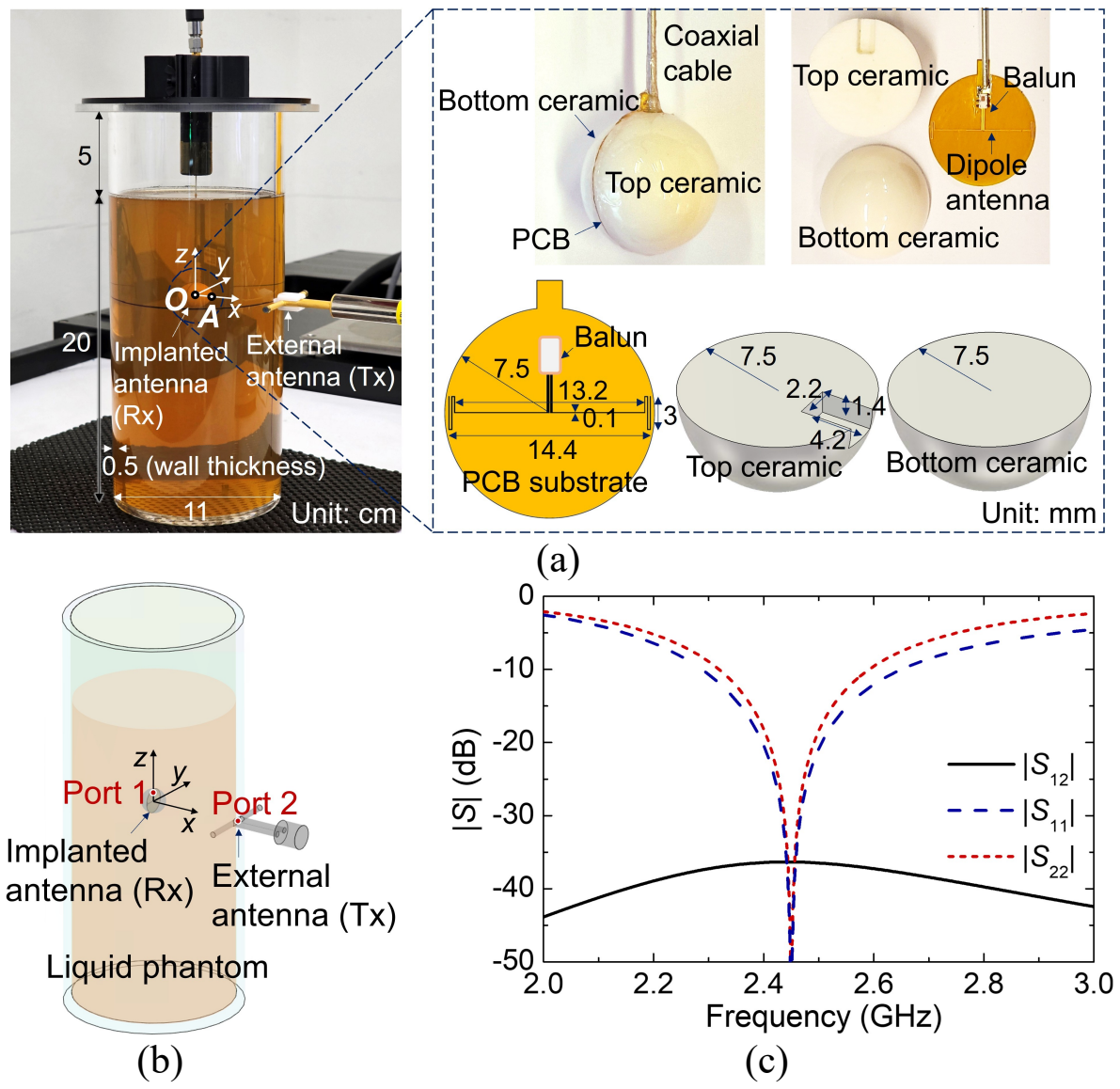

Fig. 8. (a) Experimental measurement setup of the 2.45-GHz implantable WPT system, comprising a ceramic-encapsulated implantable antenna (Rx) immersed in a liquid phantom and an external dipole antenna (Tx). (b) Numerical model and (c) simulated scattering parameters of the WPT system.

To validate the proposed assessment method, a Dosimetric Assessment System (DASY6, SPEAG) equipped with a high-precision isotropic E-field probe (EX3DV4, SPEAG) is deployed to characterize the E-field distribution within the cylindrical liquid phantom under standalone Tx excitation, as shown in Fig. 9(a). The localized root-mean-square (rms) E-field distribution, scanned on the *x-y* plane at the implant center height with a 2-mm spatial resolution, is depicted in Fig. 9(b). At the implant encapsulation boundary (point *A*), the measured *y*-directed E-field is 8.76 V/m, which corresponds to an incident power density of 1.32 $W/m^2$ approximated using the liquid's intrinsic impedance. Given that the antenna's $A_{e,impl}$ is analytically approximated as $3.75 \times 10^{-5}$ $m^2$, the estimated $P_{Rx} = -13.06$ dBm. This analytical estimate exhibits a minor deviation of only 0.68 dB from the rigorous Tx-Rx measurement baseline. For numerical verification, the simulated E-field distribution is presented in Fig. 9(c), demonstrating a highly consistent field distribution and an E-field of 9.37 V/m at point *A*, which differs from the measured value by only 0.58 dB. These minor deviations are mainly due to errors in probe positioning, E-field measurement, dielectric characterization of the phantom liquid.

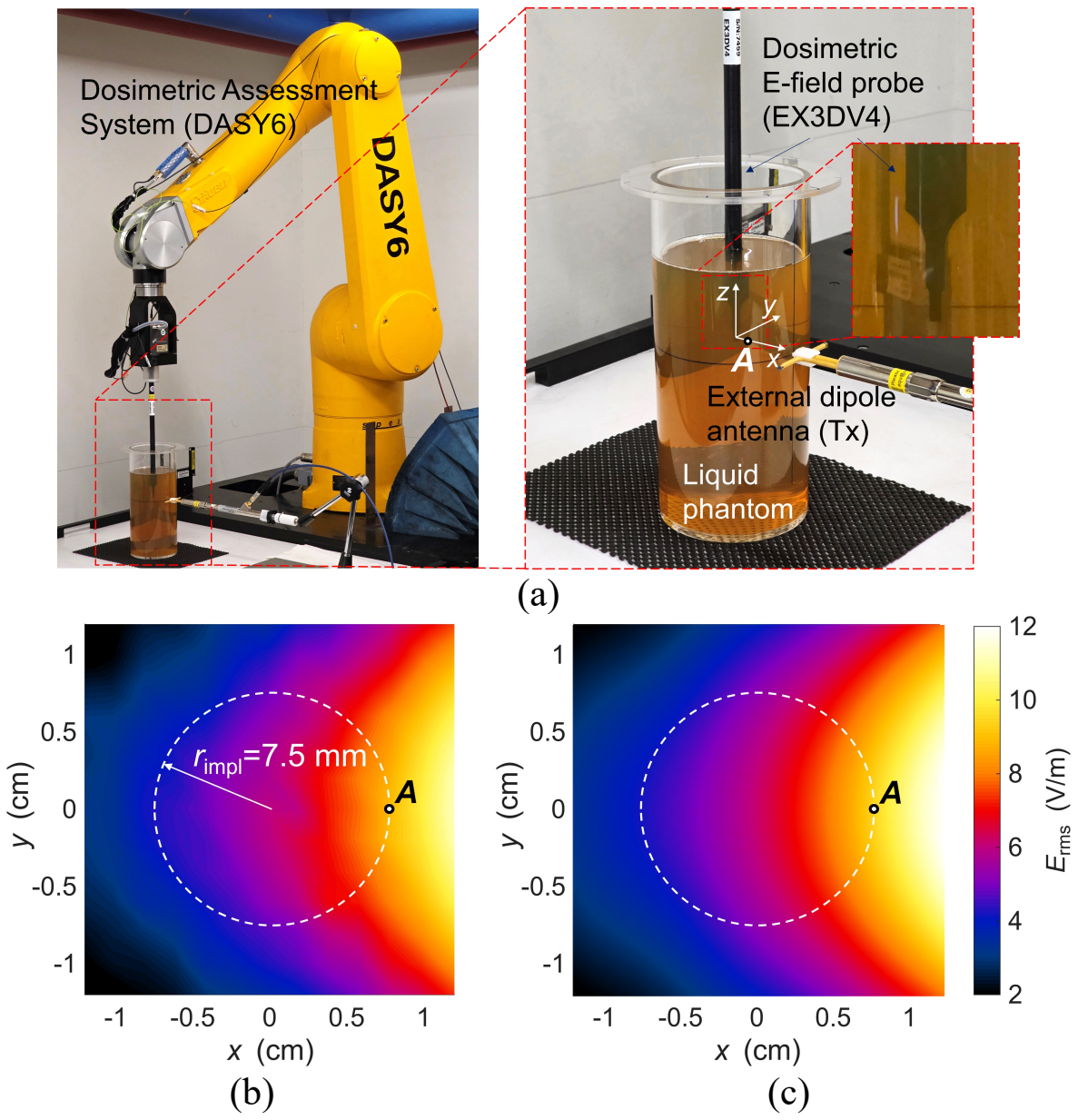

Fig. 9. (a) Experimental E-field measurement setup using the DASY6 system under standalone Tx excitation. (b) Measured and (c) simulated E-field distributions on the *x-y* plane inside the liquid phantom at 2.45 GHz.

To investigate the impact of Tx-Rx misalignment, the implanted antenna is further horizontally rotated about its center at discrete angles in the Tx-Rx setup. As summarized in Table I, the measured results closely match the analytical estimates derived from the incident E-field components at the point *A* after rotation, validating the robust applicability of the proposed method.

TABLE I
COMPARISON OF MEASURED AND ESTIMATED RECEIVED POWER

| Rotation Angle | 0° | 30° | 60° | 90° |
| --- | --- | --- | --- | --- |
| Measured $P_{Rx}$ (dBm) | −13.74 | −15.41 | −21.14 | −37.89 |
| Estimated $P_{Tx}$ (dBm) | −13.06 | −15.09 | −21.97 | −∞ |
| Deviation (dB) | 0.68 | 0.32 | −0.83 | / |

# IV. CONCLUSIONS

This paper presents an analytical model to characterize the effective aperture of implanted antennas in RF WPT systems. By incorporating implantation depth and antenna excitation modes, the model reliably captures the effective aperture degradation caused by reactive near-field coupling with surrounding biological tissues. With the approximated effective aperture, an assessment method is developed to estimate the received power from the incident power density under a Tx-only scenario. The proposed method is validated across three practical implantable RF WPT systems through simulations and measurements. The estimated results demonstrate close agreement (<1.1 dB) with the rigorous Tx-Rx results, while eliminating the complexity and cost of explicitly modeling or deploying the implant as the Rx.

Overall, the proposed analytical model and assessment method offer a computationally efficient approach for evaluating RF-powered implants, supporting rapid link-budget estimation and optimization of implant position and orientation within the host body.

## Acknowledgment

The authors express gratitude to Laboratory Technician Mr. Leif Klysner for his valuable assistance with the measurements.